\documentclass{egpubl}

\usepackage[T1]{fontenc}
\usepackage{dfadobe}
\usepackage{needspace}

\usepackage{cite}
\BibtexOrBiblatex

\electronicVersion
\PrintedOrElectronic

\usepackage{multirow}
\usepackage{float}
\usepackage{etoolbox}

\makeatletter
\patchcmd{\@maketitle}{\newpage}{}{}{}
\makeatother

\usepackage{amsmath}
\usepackage{amssymb}

\ifpdf
    \usepackage[pdftex]{graphicx}
\else
    \usepackage[dvips]{graphicx}
\fi

\usepackage{egweblnk}

\title[RT-Sculpt]
{RT-Sculpt: Real-Time Sculpting Framework for Signed Distance Fields}

\author[M. Anas \& B. Budge]
{
\begin{tabular}{cc}
\textbf{Muhammad Anas}$^{1}$ &
\textbf{Brian Budge}$^{2}$ \\[3pt]
$^{1}$NUST-SEECS &
$^{2}$Independent Researcher
\end{tabular}
}

\begin{document}
\teaser{%
    \centering
    \includegraphics[width=\linewidth]{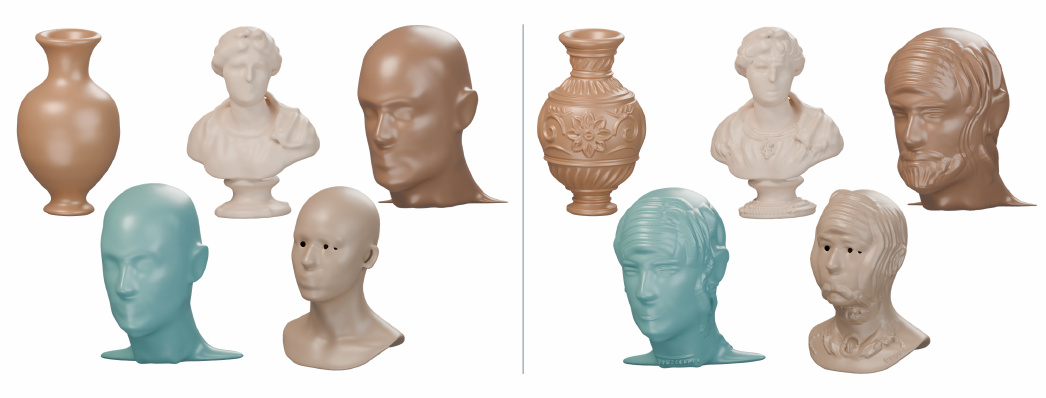}
    \caption{Sculpting an implicit surface with gradient-scaled brush strokes.}
    \label{fig:teaser}
}

\maketitle

% arXiv/preprint: suppress publication headers and footers
\thispagestyle{empty}
\pagestyle{empty}

\begin{abstract}
Interactive sculpting of neural implicit surfaces commonly incorporates edits by fine-tuning network parameters, making each edit dependent on an optimization process whose weights act globally over the represented field. We instead represent sculpting operations as explicit local residuals evaluated directly over an unchanged implicit representation. The residual magnitude is scaled using the local field gradient so that artist-specified brush depth corresponds approximately to geometric surface displacement even when the underlying field is not an exact signed distance function. This allows edits to remain spatially localized to the support of the stroke while avoiding per-stroke neural retraining. To bound evaluation cost as editing history grows, recent strokes remain analytic while older residuals are accumulated into a sparse sampled displacement cache. The same formulation operates on neural implicit fields and TSDF (Truncated Signed Distance Fields). Compared with the prior state of the art, our implementation achieving more than \(1000\times\) lower edit latency while preserving better intended surface displacements. Strokes remain individually editable after baking. When an earlier stroke is toggled, we reproject subsequent strokes in order and update the mesh and picking cache in the affected region.
\end{abstract}

\section{Introduction}
Implicit surfaces represent geometry as the zero level set of a scalar
field. Neural fields can be evaluated at continuous coordinates, with
geometric detail depending on the network and its training. Editing these
fields interactively remains challenging. 3D Neural Sculpting
(3DNS)~\cite{tzathas2023neural} and INST-Sculpt~\cite{rubab2025interactive}
incorporate brush edits through network fine-tuning. Because network
parameters are shared across space, these methods use preservation
constraints to limit changes away from the stroke.

Coiffier and Basselin~\cite{coiffier2026detail} augment a fixed neural
distance field with compactly supported radial basis functions. They
solve for the basis weights so that the corrected zero level set passes
through samples of a target surface, recovering fine detail within the
support of the correction. Park et al.~\cite{park2026sdf} deform signed
distance fields through inverse spatial mappings and use Fast Sweeping
to restore distance behavior. Other methods adapt as-rigid-as-possible
deformation to implicit geometry, either by optimizing local surface
patches~\cite{baieri2025implicit} or by regularizing the differential
properties of an implicit deformation field~\cite{djuren2026arap}.
Neural displacement fields support mesh-based processing of implicit
surfaces~\cite{noma2026neural}, while mesh-guided editing propagates
changes from an extracted mesh back to a neural field through
differentiable optimization~\cite{wang2026meshguided}.

We construct compactly supported scalar residuals directly from brush
strokes and compose them with a fixed base field. Scaling each residual
by the local gradient magnitude converts a requested brush depth into a
first-order approximation of normal surface displacement. This lets the
same brush formulation operate on neural fields, sampled truncated signed
distance fields, and hybrid representations. Analytic residuals vanish
outside their stroke support. To reduce the cost of evaluating long edit
histories, we keep recent strokes analytic and bake older residuals into
a sparse displacement grid.
\section{Method}
\label{sec:method}

3DNS~\cite{tzathas2023neural} constructs a local edit by generating
surface targets around a selected point. Given a brush center $p_0$,
normal $n_0$, and tangent-plane basis $E_0$, offsets $\xi$ are sampled
within a disk of radius $r$. Let $\Pi_-$ denote projection onto the
pre-edit zero level set. The displaced target is
\begin{equation}
    p'(\xi)
    =
    \Pi_-(p_0+E_0\xi)
    +
    B_{r,s}(\xi)n_0 ,
    \label{eq:3dns-target}
\end{equation}
where $B_{r,s}$ is the brush profile with radius $r$ and signed
strength $s$. These displaced samples are combined with samples from
the unchanged surface to fine-tune the neural field.

INST-Sculpt~\cite{rubab2025interactive} extends this construction to
a stroke $\gamma(u)$. At a stroke sample $u_i$, let $t_i$ and $n_i$
denote the tangent and surface normal, with lateral direction
$n_i\times t_i$. For lateral offsets $v_j\in[-r,r]$, it constructs
\begin{equation}
\begin{aligned}
    p_{ij}
        &= \Pi_-\!\left(
        \gamma(u_i)+v_j(n_i\times t_i)
        \right),\\
    p'_{ij}
        &= p_{ij}
        +m(u_i)B_{r,s}(v_j)n_i .
\end{aligned}
\label{eq:inst-targets}
\end{equation}

Both methods then fine-tune a neural field $f_\theta$ using the edited
surface targets together with preservation and regularization samples.
Their objectives contain surface, normal, Eikonal, and off-surface
terms of the form
\begin{equation}
\begin{aligned}
\mathcal L(\theta)={}&
    \lambda_s\,\mathbb E_{\mathcal T}|f_\theta(p)|
    +
    \lambda_n\,\mathbb E_{\mathcal T}
        [1-\cos(\nabla f_\theta(p),n)]\\
    &+
    \lambda_e\,\mathbb E_{\mathcal Q}
        \bigl|\|\nabla f_\theta(x)\|-1\bigr|
    +
    \lambda_b\,\mathbb E_{\mathcal Q}
        e^{-\alpha|f_\theta(x)|},
\end{aligned}
\label{eq:prior-fitting}
\end{equation}
where $\mathcal T$ contains oriented surface targets and
$\mathcal Q$ contains off-surface samples. The optimized network
represents the edited surface through its new zero level set.

Our method instead keeps the base representation fixed and evaluates
each stroke directly as a correction to the field.

\subsection{Base Field}
\label{sec:base_field}

Let $F_0$ denote the base implicit field, with initial surface
\begin{equation}
    \mathcal S_0
    =
    \{x\in\mathbb R^3 : F_0(x)=0\}.
\end{equation}
Our formulation only requires that $F_0(x)$ and its spatial gradient
can be evaluated. The base representation may therefore be either a
discrete distance field or a neural implicit field.

For mesh inputs, we construct a sparse TSDF in the normalized domain
$[-1,1]^3$. With $N_0$ lattice sites per axis, the grid spacing is
\begin{equation}
    h_0=\frac{2}{N_0-1}.
\end{equation}
For neural inputs, $F_0$ is given directly by the frozen neural field.
In both cases, the base field remains unchanged during sculpting.

\subsection{Surface Attachment}
\label{sec:surface_attachment}

We obtain stroke controls by ray picking. Two controls define a
linear path, while longer paths are interpolated using a Catmull--Rom
spline. The path is sampled and projected onto the surface produced by
all preceding edits, allowing new strokes to follow geometry created by
earlier strokes.

For stroke $i$, let $F_{i-1}$ denote the field immediately before the
stroke. A seed $p$ is projected toward its zero level set using
\begin{equation}
    p \leftarrow
    p -
    \frac{F_{i-1}(p)}
         {\|\nabla F_{i-1}(p)\|^2}
    \nabla F_{i-1}(p).
    \label{eq:projection}
\end{equation}
For a TSDF, the gradient is estimated from neighboring field samples;
for a neural field, it is evaluated from the network.

The projected samples form the stroke centerline. At each sample
$p_j$, we store its surface normal $n_j$ and local gradient magnitude
\begin{equation}
    g_j
    =
    \|\nabla F_{i-1}(p_j)\|.
    \label{eq:gradient_magnitude}
\end{equation}
The projected samples are used for field evaluation, while the
original stroke controls and brush parameters are retained for replay.

\subsection{Analytic Stroke Evaluation}
\label{sec:analytic_stroke}

INST-Sculpt~\cite{rubab2025interactive} projects laterally
offset samples onto the surface and displaces them to construct
training targets. We retain its local stroke parameterization
but project only the centerline and evaluate the brush profile
directly at each field query.

\begin{figure}[t]
    \centering
    \includegraphics[width=\linewidth]
    {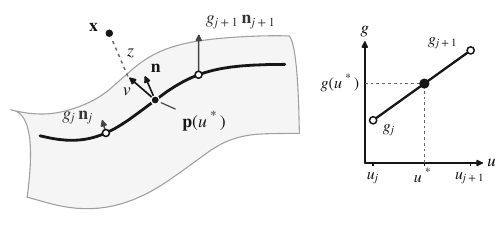}
    \caption{Analytic stroke evaluation. Left, the closest
    centerline point defines the local frame and lateral
    coordinate $v$. Right, the same stroke parameter determines
    the interpolated gradient magnitude $g(u^\ast)$.}
    \label{fig:analytic_stroke}
\end{figure}

Let $\mathbf{p}(u)$, $u\in[0,1]$, denote the projected
centerline, represented as a polyline through samples
$\mathbf{p}_j$. For a query $\mathbf{x}$, we find the
closest centerline point by solving
\begin{equation}
    u^\ast =
    \arg\min_{u\in[0,1]}
    \|\mathbf{x}-\mathbf{p}(u)\|^2.
    \label{eq:closest_stroke}
\end{equation}
As illustrated in Fig.~\ref{fig:analytic_stroke}, the selected
segment defines the unit tangent $\mathbf{t}$. We interpolate
the endpoint normals, remove the tangent component, and
normalize the result to obtain $\mathbf{n}$. Writing
$\boldsymbol{\delta}=\mathbf{x}-\mathbf{p}(u^\ast)$,
the signed lateral coordinate $v$ and normal distance $z$ are
\begin{equation}
    v=\boldsymbol{\delta}\cdot
    (\mathbf{n}\times\mathbf{t}),
    \qquad
    z=|\boldsymbol{\delta}\cdot\mathbf{n}|.
    \label{eq:stroke_coordinates}
\end{equation}

\Needspace{5\baselineskip}
Following INST-Sculpt~\cite{rubab2025interactive}, we combine
the lateral brush profile $B_{r_i,s_i}$ of radius $r_i$ and
intensity $s_i$ with longitudinal modulation $m_i$ to obtain
the requested normal displacement
\begin{equation}
    d_i(\mathbf{x}) =
    m_i(u^\ast)\,B_{r_i,s_i}(v).
    \label{eq:brush_displacement}
\end{equation}

Since the implicit field need not be an exact signed distance
function, geometric displacement and field-value change may
differ. At a regular surface point $\mathbf{q}$ with
$F_{i-1}(\mathbf{q})=0$ and unit gradient direction
$\mathbf{n}_{\mathbf{q}}$, a first-order Taylor expansion gives
\begin{equation}
    F_{i-1}(\mathbf{q}+d\mathbf{n}_{\mathbf{q}})
    \approx d\,\|\nabla F_{i-1}(\mathbf{q})\|.
    \label{eq:gradient_scaling}
\end{equation}
We therefore store the pre-edit gradient magnitude
$g_j=\|\nabla F_{i-1}(\mathbf{p}_j)\|$ at each projected
sample and interpolate it along the selected segment,
\begin{equation}
    g(u^\ast)=(1-\lambda)g_j+\lambda g_{j+1},
    \qquad
    \lambda=\frac{u^\ast-u_j}{u_{j+1}-u_j}.
    \label{eq:gradient_interpolation}
\end{equation}
The resulting scalar converts the requested displacement
into field units without additional gradient evaluations
at query time.

The brush profile bounds the lateral extent of the edit.
To restrict its normal extent, we introduce a full-strength
core of half-width $c_i$ and an outer support boundary
$\beta_i>c_i$. Using the quintic falloff of
3DNS~\cite{tzathas2023neural}, we define
\begin{equation}
\begin{aligned}
    a(z) &= \operatorname{clamp}\!\left(
    \frac{z-c_i}{\beta_i-c_i},0,1\right),\\
    W_i(z) &= 1-10a(z)^3+15a(z)^4-6a(z)^5.
\end{aligned}
\label{eq:normal_window}
\end{equation}
We choose $c_i$ to cover the maximum requested displacement,
preserving full strength over the intended surface travel
before smoothly tapering to zero at $\beta_i$.

Combining these terms, we update the implicit field as
\begin{equation}
\begin{aligned}
    D_i(\mathbf{x}) &=
    g(u^\ast)\,d_i(\mathbf{x})\,
    W_i(z)\,C_i(\mathbf{x}),\\
    F_i(\mathbf{x}) &=
    F_{i-1}(\mathbf{x})-D_i(\mathbf{x}),
\end{aligned}
\label{eq:field_composition}
\end{equation}
where $C_i$ smoothly attenuates the correction beyond the
selected segment's endpoints. The edited surface is the
zero level set of $F_i$, and the field remains unchanged
outside the stroke's support.
\subsection{Sparse displacement baking}

As the stroke history grows, the field evaluator would otherwise
visit a growing list of analytic corrections. We periodically bake
a prefix of the history into a separate sparse displacement lattice.
For $k$ committed entries and a bake interval of $K>0$ entries, the
baked prefix ends at $m=K\lfloor k/K\rfloor$. At a displacement-grid
node $y$ we store
\begin{equation}
    B_m[y]=\sum_{\substack{i\le m\\ i\ \mathrm{enabled}}}D_i(y).
    \label{eq:bake-grid}
\end{equation}
We assign the strokes to bricks using conservative bounds around the
individual segments. The CUDA bake evaluates the sum of overlapping
corrections at the brick's lattice sites. Bricks whose samples are all
zero need no displacement allocation.

At runtime, $B_m(x)$ is the trilinear interpolation of the stored
node values. A query in an unallocated displacement brick receives
zero. With $\mathcal L$ denoting the enabled entries after $m$, the
composed field is
\begin{equation}
    F_k(x)=F_0(x)-B_m(x)-\sum_{i\in\mathcal L}D_i(x).
    \label{eq:runtime-field}
\end{equation}
The committed state therefore has at most $K-1$ live history entries.
The displacement lattice has its own resolution, since it must
represent brush features that can be narrower than features in the
base. Its spacing controls the approximation introduced by replacing
analytic evaluations with interpolated values. Setting $K=0$ uses
the entire history analytically.
Toggling an earlier stroke can change the surface on which later strokes were drawn. We replay the affected strokes in chronological order using their saved controls. For each affected stroke in the baked prefix, we mark the bricks covered by its previous or revised support. We then recompute each marked brick from all enabled strokes in the baked prefix that overlap it. Including the previous support clears stale displacement where a stroke has moved away or been disabled.

\subsection{Incremental extraction and interaction}

For a committed stroke edit, we form a dirty box enclosing the
previous and revised supports of the affected strokes. If the bake
boundary changes, the box also includes the supports of strokes
that move between analytic evaluation and the cache. We expand
the box by one displacement-grid cell to cover interpolation and
select surface bricks whose sampling domains intersect it.

The viewer samples the composed field on CUDA. By default, the CPU
extracts the sampled zero set in each selected brick using marching
tetrahedra. For an edge with endpoints $x_a,x_b$ and opposite field
signs, the crossing parameter is computed from
\begin{equation}
    t=\frac{F_k(x_a)}{F_k(x_a)-F_k(x_b)},
    \qquad x_{\mathrm{iso}}=x_a+t(x_b-x_a).
    \label{eq:surface-crossing}
\end{equation}
An extra layer of samples around each brick supplies centered
differences across interior brick boundaries. We interpolate and
normalize the resulting gradients at the zero crossings to obtain
compatible normals across brick seams.

During a drag, each preview starts from the last committed history
and temporarily replaces the affected mesh bricks. Releasing the
brush commits one history entry and refreshes the near-surface
truncated signed distance field (TSDF) cache around the changed
geometry.

To refresh the cache, we gather nearby triangles from the committed
mesh and build a bounding volume hierarchy (BVH) on CUDA. We order
the triangles by the Morton codes of their centroids, group
consecutive triangles into leaves, and compute axis-aligned
bounding boxes bottom-up. For each cache sample $y$, the distance
from $y$ to a node's box is a lower bound on the distance to any
triangle in that node. The traversal initializes the best distance
to the search radius and skips a node whenever its lower bound
exceeds the best distance found so far. This reduces the number
of point--triangle distance evaluations needed to refresh the
cache. The nearest-triangle distance supplies the magnitude, and
the sign is taken from $F_k(y)$.

For cursor picking, ray--box tests against the cached bricks
identify candidates, and the nearest valid ray--triangle
intersection on the committed mesh determines the hit. An early
history toggle can require replaying a long suffix. The resulting
surface update covers the supports of strokes that were removed,
moved, or recomputed.
\section{Results}

We compare quantitatively with INST-Sculpt~\cite{rubab2025interactive}
on six shapes: sphere, Stanford Bunny~\cite{turk1994zippered}, bust,
pumpkin, torus, and frog. The remaining 3D model assets are sourced
from TurboSquid~\cite{turbosquid}. All comparisons use identical
initial SIREN weights, stroke controls, and brush settings.

\subsection{Sampling and latency.}
Table~\ref{tab:inst_sculpt_timing} varies the centerline sample
count for one fixed sphere stroke. In the timing experiment,
INST-Sculpt fine-tunes for 50 epochs. We measure when the edited
field becomes queryable and when the edited surface is ready for
picking.

\subsection{Edit accuracy.}
We apply a quintic normal displacement to a high-resolution mesh
reconstructed from the unedited field to obtain a shared reference.
Each edit uses 12 centerline samples, radius $0.08$, and intensity
$0.06$. INST-Sculpt fine-tunes for 100 epochs. We extract both
surfaces on a $129^3$ lattice and compute symmetric Chamfer distance
using $100{,}000$ area-weighted points per surface, both globally and
within a tube of one brush radius. Table~\ref{tab:inst_sculpt_chamfer}
reports the mean over 10 paired edits per shape.

\begin{table}[htbp]
\centering
\caption{Mean editing time over 10 paired trials per sample count.
Speedup compares the field-ready endpoint. The last column includes
CPU remeshing and picking-cache refresh for the analytic viewer.}
\label{tab:inst_sculpt_timing}
\footnotesize
\setlength{\tabcolsep}{3pt}
\renewcommand{\arraystretch}{1.15}
\begin{tabular}{|r|r|r|r|}
\hline
\multirow{2}{*}{\textbf{Samples}}
& \multicolumn{2}{c|}{\textbf{Field ready (s)}}
& \multirow{2}{*}{\textbf{Speedup}} \\
\cline{2-3}
& \textbf{Analytic} & \textbf{INST-Sculpt} & \\
\hline
  8 & 0.000322 & 0.971 & $3{,}018\times$ \\ \hline
 16 & 0.000187 & 0.971 & $5{,}179\times$ \\ \hline
 32 & 0.000318 & 0.950 & $2{,}982\times$ \\ \hline
 64 & 0.000237 & 1.035 & $4{,}376\times$ \\ \hline
128 & 0.000368 & 0.939 & $2{,}549\times$ \\ \hline
\end{tabular}
\end{table}

\begin{table}[htbp]
\centering
\caption{Mean symmetric Chamfer distance ($\times 10^3$, lower is
better) over 10 paired edits per shape. Each comparison uses
100,000 points per surface for the whole-surface or stroke-tube
measurement.}
\label{tab:inst_sculpt_chamfer}
\footnotesize
\setlength{\tabcolsep}{3pt}
\renewcommand{\arraystretch}{1.15}
\begin{tabular}{|l|r|r|r|r|}
\hline
\multirow{2}{*}{\textbf{Shape}}
& \multicolumn{2}{c|}{\textbf{Whole surface}}
& \multicolumn{2}{c|}{\textbf{Stroke tube}} \\
\cline{2-5}
& \textbf{Analytic} & \textbf{INST-Sculpt}
& \textbf{Analytic} & \textbf{INST-Sculpt} \\
\hline
Sphere  & 6.76 & 7.34 & 3.51 & 19.84 \\ \hline
Bunny   & 8.38 & 8.85 & 8.09 & 12.60 \\ \hline
Bust    & 6.74 & 7.06 & 6.81 & 14.35 \\ \hline
Pumpkin & 8.20 & 8.45 & 7.68 & 13.56 \\ \hline
Torus   & 5.53 & 6.02 & 4.79 & 17.03 \\ \hline
Frog    & 7.72 & 7.96 & 8.90 & 13.77 \\ \hline
\textbf{Mean} & \textbf{7.22} & \textbf{7.61}
              & \textbf{6.63} & \textbf{15.19} \\ \hline
\end{tabular}
\end{table}

% \begin{table}[htbp]
% \centering
% \caption{Effect of centerline sample count on edit accuracy for a
% fixed sphere stroke. Values are symmetric Chamfer distances
% ($\times 10^3$, lower is better).}
% \label{tab:inst_sculpt_samples}
% \footnotesize
% \setlength{\tabcolsep}{3pt}
% \renewcommand{\arraystretch}{1.15}
% \begin{tabular}{|r|r|r|r|r|}
% \hline
% \multirow{2}{*}{\textbf{Samples}}
% & \multicolumn{2}{c|}{\textbf{Whole surface}}
% & \multicolumn{2}{c|}{\textbf{Stroke tube}} \\
% \cline{2-5}
% & \textbf{Analytic} & \textbf{INST-Sculpt}
% & \textbf{Analytic} & \textbf{INST-Sculpt} \\
% \hline
%   8 & 6.79 & 7.37 & 5.01 & 23.94 \\ \hline
%  16 & 6.79 & 7.28 & 5.02 & 19.40 \\ \hline
%  32 & 6.80 & 7.35 & 5.04 & 15.85 \\ \hline
%  64 & 6.80 & 7.18 & 5.04 & 11.65 \\ \hline
% 128 & 6.81 & 7.22 & 5.05 &  9.33 \\ \hline
% 512 & 6.82 & 7.19 & 5.25 & 11.45 \\ \hline
% \end{tabular}
% \end{table}

\bibliographystyle{eg-alpha-doi}
\bibliography{references}

\end{document}